\documentclass[aps,prl,reprint,superscriptaddress,amsmath,amssymb,longbibliography]{revtex4-2}

\usepackage{graphicx}
\usepackage[colorlinks=true,linkcolor=blue,citecolor=blue,urlcolor=blue]{hyperref}

\newcommand{\dd}{\mathrm{d}}
\newcommand{\pd}{\partial}
\newcommand{\Lie}{\mathcal{L}}
\newcommand{\prlsec}[1]{\textit{#1}---}
\newcommand{\emapp}[2]{\setcounter{equation}{0}%
  \renewcommand{\theequation}{#1\arabic{equation}}%
  \renewcommand{\theHequation}{#1\arabic{equation}}%
  \textit{Appendix #1: #2}---}

\begin{document}

\title{Is time travel possible?}

\author{Michael J. Landry}
\email{mjlandry@mit.edu}
\affiliation{Quantum Measurement Group, MIT, Cambridge, MA 02139, USA}
\affiliation{Department of Nuclear Science and Engineering, MIT, Cambridge, MA 02139, USA}
\affiliation{Department of Physics, MIT, Cambridge, MA 02139, USA}
\author{Mingda Li}
\email{mingda@mit.edu}
\affiliation{Quantum Measurement Group, MIT, Cambridge, MA 02139, USA}
\affiliation{Department of Nuclear Science and Engineering, MIT, Cambridge, MA 02139, USA}

\date{\today}

\begin{abstract}
Can a traveler return to the past with a memory of the future?
Entropy cannot increase monotonically around a closed timelike curve,
seemingly precluding a consistent arrow of time. However, the second law
constrains local entropy production, leaving the entropy sampled along the
curve free. We show that diffusion in the G\"odel universe sustains a single
arrow around such a curve even as the sampled entropy rises and falls. A
traveler on an open helix ages while returning to the same dust earlier in
its history. This yields a criterion for whether a proposed time machine
obeys the second law.
\end{abstract}

\maketitle

\begin{figure}[t]
\includegraphics[width=\columnwidth]{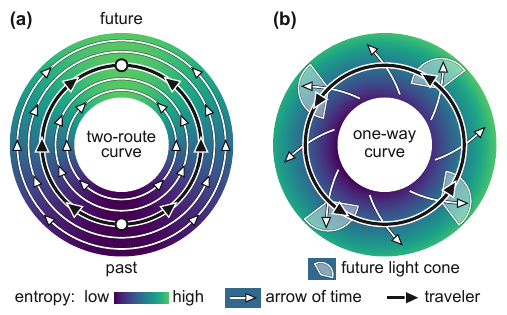}
\caption{Two kinds of closed timelike curve. In both panels the curve (black)
is the same, color shows the entropy of the matter, white arrows show the
arrow of time $e^\mu$ along the worldlines of the matter, and black arrows
show the direction of travel $k^\mu$. (a) Two-route curve: the matter itself
goes around, and its entropy has to return to its starting value. The arrow
of time points away from the entropy minimum on both sides and reverses at
the two dots. An observer can go from the past to the future by either side, as the black
arrows indicate, but cannot go around, because $e_\mu k^\mu$ would change sign at the dots.
(b) We show that a second kind of CTC is possible. On this
\emph{one-way curve}, successive elements of matter cross the curve and
carry entropy away. In general the traveler may encounter both rising and falling entropy
densities along the way, although for simplicity we have drawn the entropy
uniform around the curve. In either case $k^\mu$ remains in the future light cone (fans) selected by
$e^\mu$ throughout the circuit, so $e_\mu k^\mu<0$ everywhere.}
\label{fig:circle}
\end{figure}

\prlsec{Introduction} Einstein's theory of General Relativity permits spacetimes that contain
closed timelike curves (CTCs), namely worldlines that move forward in time at
every step but nevertheless return to the event at which they began. Examples
include G\"odel's rotating universe~\cite{Godel1949}, traversable
wormholes~\cite{Morris1988}, and pairs of warp
drives~\cite{Alcubierre1994,Everett1996}. It is usually taken for granted
that a CTC is a time machine, i.e.~that an observer who follows the curve
arrives in his own past. The paradoxes that would then arise have motivated
consistency conditions on the physics near such
curves~\cite{Friedman1990,Novikov1992,Deutsch1991} as well as the conjecture
that the laws of physics forbid them altogether~\cite{Hawking1992}.

But what should we mean by travel into the past? A curve drawn on a spacetime
diagram does not tell us which of its points come earlier. For an observer,
the past consists of the events of which he holds records. Records are, in turn,
made by irreversible processes. As a rule of thumb, the arrow of time
is fixed by entropy; we remember yesterday and cannot remember tomorrow
as entropy is produced in one direction only~\cite{Mlodinow2014}. Thus,
to claim that a time machine exists, we need to show that an observer can
arrive at an earlier event while still remembering later ones.

A familiar objection is that the entropy of a system on a closed
worldline must return to its initial value after a complete circuit. Earlier analyses have argued for a reversal of
the thermodynamic arrow along the curve~\cite{Rovelli2019,Nikolic2006}
or for the erasure of records in an isolated system that recurs after one
turn~\cite{Gavassino2025}. Figure~\ref{fig:circle}(a) illustrates the first
possibility. An observer can reach the entropy maximum at the top from the
minimum at the bottom by either route, but neither route leads back to the
bottom along the local arrow of time. Notice, however, that a closed curve
need not trace the history of a single material system, as a traveler can
encounter different elements of matter along the way.

Where does the local notion of past and future come from in the first place?
It turns out that the matter plays a central role here. In order for a physical system to have a meaningful notion of past and future, it must contain some distribution of matter whose entropy can increase through time; this matter will pick out a local rest frame. Without such a frame we could assemble closed curves,
for instance out of faster-than-light signals, whose events have no preferred
ordering whatsoever. With it, the direction in which the matter produces
entropy tells us which half of the local light cone is the future. We will
refer to this field of directions as the arrow of time.

Our purpose in this Letter is to point out that the entropy argument above
runs together two different statements, and that separating them leaves room
for time machines of a restricted kind. The second law states that entropy is
produced toward the future at every point. It does not state, however, that
the entropy met along every future-directed path increases. Someone who walks from the
mouth of a river toward its spring meets younger and younger water, even
though every parcel of water only grows older. It is therefore the production
of entropy that defines the arrow of time, whereas the entropy met along a
line is free to rise or fall. If the matter that carries the entropy flows across a closed
curve without going around it, as in Fig.~\ref{fig:circle}(b), then the arrow
may keep one sense around the whole curve.

To demonstrate that this intuition can be realized, we will work out a toy
model,
namely a conserved charge diffusing through the rotating dust of the G\"odel
universe. We describe it with the effective field theory (EFT) of diffusion
on the Schwinger-Keldysh contour~\cite{Crossley2017,Liu2018}, from which the
second law can be derived~\cite{Glorioso2016}. We will find that entropy is
produced toward the future of the dust at every point, and that the closed
timelike circles of G\"odel's solution point toward that future all the way
around. Moreover, an observer on a neighboring open path returns to the same element of
dust at an earlier moment of its history. If instead we
close up the worldlines of the dust itself, only equilibrium survives in the diffusion model. Throughout we use the mostly-plus signature and units
with $c=k_B=1$.

\prlsec{Two kinds of closed curve}We will now make these statements more
concrete. Suppose that spacetime is filled with matter in local equilibrium,
and let $u^\mu$ and $S^\mu$ denote the four-velocity and entropy
current of the matter, respectively. The local second law reads $\nabla_\mu S^\mu\geq0$. Notice that this inequality singles out a sign for
$u^\mu$, as the same matter described with $-u^\mu$ in place of $u^\mu$
would have its disturbances grow when they should relax. We define the arrow
of time $e^\mu=\pm u^\mu$ to be the direction in which entropy is
produced~\footnote{In equilibrium no entropy is produced, but the arrow
is still defined as the direction in which any small disturbance would
relax.}. Let $k^\mu=\dd x^\mu/\dd\lambda$ be the tangent to the
traveler's proposed path, parameterized by $\lambda$. It need not be
parallel to the matter four-velocity $u^\mu$. The traveler moves toward
the local future wherever $e_\mu k^\mu<0$ (note the mostly-plus convention).

As $e^\mu$ and $k^\mu$ are both timelike, $e_\mu k^\mu$ can never pass
through zero. Its sign can therefore change along a curve only at a point
where the arrow itself flips, as illustrated by the extrema in Fig.~\ref{fig:circle}(a).
An extremum of the entropy density sampled along the path alone does
not imply a flip. Around a closed curve the number of flips is
necessarily even. We will call a CTC with at least two flips a two-route curve, as in
Fig.~\ref{fig:circle}(a), and a CTC with none a one-way curve. Our proposal
is that only a one-way curve can serve as a time machine, as only then
do the records of an observer accumulate in a single sense along it.

Must the entropy then increase all the way around a one-way curve? As we
will see, it need not. Let $s=-u_\mu S^\mu$ be the entropy density in the rest frame of the
matter and let $\lambda$ parameterize the curve. Decomposing $k^\mu$ into its
parts along and orthogonal to $u^\mu$ gives
\begin{equation}
\frac{\dd s}{\dd\lambda}=(-u_\nu k^\nu)\,u^\mu\pd_\mu s+k_\perp^\mu\pd_\mu s,
\label{eq:decomp}
\end{equation}
where $k_\perp^\mu$ is the projection of $k^\mu$ orthogonal to $u^\mu$.
Notice that the first term is the rate at which the entropy of a given
element of matter changes, multiplied by a factor that is positive on a
one-way curve. By contrast, the second term accounts for the difference in entropy
between the neighboring elements that the curve crosses. Around a closed
curve the left-hand side integrates to zero, meaning that the two terms on
the right must cancel on average. We have thus recovered the river analogy in
equations. In more formal terms, earlier arguments identified the arrow of
time with the gradient of the entropy~\cite{Rovelli2019,Nikolic2006}, which
is an exact one-form and therefore integrates to zero around any loop. The arrow $e^\mu$ is instead an
orientation of the light cones, and a closed curve places no such
restriction on it.

Further, \eqref{eq:decomp} places two requirements on a time machine. First,
the matter must not go around the curve itself. If it did, we would
have
$k_\perp^\mu=0$, the second term would vanish, and the first term alone would
have to integrate to zero. Second, the observer cannot be an isolated system
on an exactly closed worldline, as its state would then have to be
periodic and no net record could survive a full
circuit~\cite{Gavassino2025}. We therefore consider a traveler modeled as an open
system that can export entropy to the surrounding matter~\footnote{An early form of this idea is the observation that an object whose worldline closes can persist only by drawing on external systems~\cite{Lossev1992}.} and assume that the traveler's arrow agrees with $e^\mu$~\footnote{This agreement is an assumption about systems that exchange entropy. Two weakly coupled systems can maintain opposite arrows~\cite{Schulman1999}.}. The traveler follows an open path to an earlier event.

\prlsec{A toy model}Can a one-way curve exist? To answer this question we
need a spacetime with CTCs and matter whose entropy production we can
compute. A simple choice is the G\"odel
universe~\cite{Godel1949}, where rotating dust of positive density and a negative
cosmological constant suffice to support CTCs without exotic
negative-energy matter. The line element in cylindrical coordinates is
\begin{multline}
\dd s^2=4a^2\big[-(\dd t+\sqrt2\sinh^2\!r\,\dd\phi)^2+\dd r^2\\
+\sinh^2\!r\cosh^2\!r\,\dd\phi^2+\dd z^2\big],
\label{eq:metric}
\end{multline}
where $a$ is a constant length and $\phi$ has period
$2\pi$~\footnote{G{\"o}del's solution is supported by dust of density $\rho$
and a cosmological constant $\Lambda$, with
$8\pi G\rho=-2\Lambda=1/a^2$. Neither enters our analysis, as we treat the
geometry as a fixed background.}. It is filled with dust of four-velocity
$u=(2a)^{-1}\pd_t$, which rotates rigidly with vorticity $1/(\sqrt2a)$.
Three features make this spacetime convenient for our purposes. First, $u^\mu$
is a globally defined Killing field, such that the dust can sit in thermal
equilibrium at a uniform temperature $1/\beta$. Second, the worldlines of the
dust are open; each runs over $-\infty<t<\infty$ at fixed $(r,\phi,z)$, and
$\tau=2at$ is the proper time along it. Third, the circles of constant $t$,
$r$ and $z$ have tangent $k=\pd_\phi$ with
\begin{equation}
k_\mu k^\mu=4a^2\sinh^2\!r\,(1-\sinh^2\!r),\quad
u_\mu k^\mu=-2\sqrt2\,a\sinh^2\!r.
\label{eq:circle}
\end{equation}
As a result, we see that every circle with $\sinh r>1$ is a CTC. Notice that such circles
pass through every point, as the spacetime is homogeneous.

For the matter we take a conserved $U(1)$ charge that diffuses through the
dust, whose EFT is built from a chemical potential $\mu$, which we measure from
its equilibrium value, and from $u^\mu$, which tells us how to split
spacetime into time and space at each point. The construction is reviewed in
the End Matter; here we only need its output. To leading order in derivatives
the charge and the entropy currents are, respectively,
\begin{align}
J^\mu&=\chi\mu\,u^\mu-\sigma\Delta^{\mu\nu}\pd_\nu\mu,\nonumber\\
S^\mu&=-\tfrac12\beta\chi\mu^2\,u^\mu+\beta\sigma\mu\,\Delta^{\mu\nu}\pd_\nu\mu,
\label{eq:currents}
\end{align}
where $\chi$ is the susceptibility, $\sigma\geq0$ is the conductivity, and
$\Delta^{\mu\nu}=g^{\mu\nu}+u^\mu u^\nu$ projects orthogonally to the dust.
Then conservation of charge, $\nabla_\mu J^\mu=0$, implies
\begin{equation}
\nabla_\mu S^\mu=\beta\sigma\,\Delta^{\mu\nu}\pd_\mu\mu\,\pd_\nu\mu\geq0.
\label{eq:secondlaw}
\end{equation}
Thus the second law holds at every point of the G\"odel universe, CTCs
notwithstanding. This result follows (see End Matter) from the so-called dynamical KMS symmetry~\cite{Liu2018}, which encodes the fact that the medium is in local thermal equilibrium, and whose existence at the level of the macroscopic theory requires a time-reversing symmetry of the microphysics. For the
G\"odel universe, the most convenient such microphysical symmetry is given by
$(t,\phi)\to(-t,-\phi)$.

We may now read off the arrow of time. Equation~\eqref{eq:secondlaw} was
derived with $u^\mu$ pointing toward increasing $t$, and hence
$e^\mu=u^\mu$.
As the dust and its local four-velocity are defined on the whole spacetime, the
arrow never flips. From~\eqref{eq:circle} we then have $e_\mu k^\mu<0$ at
every point of every closed timelike circle. We therefore conclude that these
circles are one-way curves in the sense defined above.

\begin{figure}[t]
\includegraphics[width=\columnwidth]{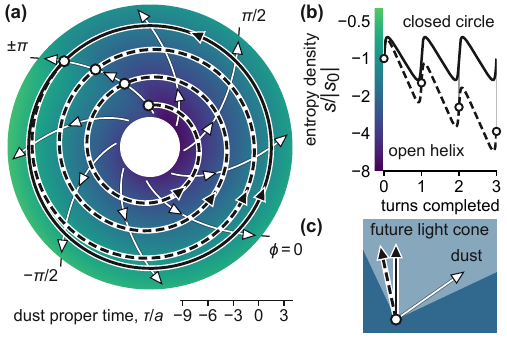}
\caption{Entropy of the G\"odel dust in the relaxing
state~\eqref{eq:solution}, on the cylinder $\sinh r=1.5$ in the plane $Z=0$,
for $D/a=0.05$ and $qa=1.2$. (a) The cylinder drawn as a ring whose radius is
the proper time $\tau$ of the dust. Color shows the entropy density $s$ in
units of its magnitude $|s_0|$ at the starting event. It rises along every
dust worldline (white arrows, which show the arrow of time $e^\mu$). Each
worldline has fixed $\phi$, and we have drawn it leaning toward the direction
of travel. The open helix with $\epsilon=0.25$ (dashed) leaves the closed
circle (solid) and returns to the same dust (dots) earlier by
$4\pi a\epsilon=\pi a$ after each turn. (b) Entropy density that a traveler
meets on the way, on a logarithmic scale. On the circle it is periodic. On
the helix it drops after each turn, with $|s|$ larger by the factor
$e^{8\pi\Gamma a\epsilon}\approx1.57$, because the traveler returns to the
same dust at an earlier moment of its history. (c) The tangents $k^\mu$ of
both curves lie in the future light cone together with $e^\mu$, meaning that
$e_\mu k^\mu<0$ throughout. Entropy production is positive at every event on
both curves.}
\label{fig:godel}
\end{figure}

\prlsec{Going around}What does an observer see along such a curve? We
should expect the entropy he meets to rise and fall in the manner
of~\eqref{eq:decomp} while the dust produces entropy toward the local future at
every step. To check this expectation we will need a solution that is out of
equilibrium. A convenient one is
\begin{equation}
\mu=\delta\,e^{-\Gamma T}\cos(qZ),\qquad T=\tau+aF(r,\phi),
\label{eq:solution}
\end{equation}
where $Z=2az$ is the proper distance along the axis, $\delta$ is a constant
amplitude, and $\Gamma=Dq^2$ up to corrections of relative order $D^2q^2$,
with $D=\sigma/\chi$ the diffusion constant. The function $F$,
given in the End Matter, is periodic in $\phi$. This solution describes a ripple of charge
that every element of dust watches relax in the same way, such that $T$ is the
reading of a clock carried by each element. In particular, the entropy
density is
$s=-\tfrac12\beta\chi\mu^2$, which rises toward zero along every dust
worldline, and from~\eqref{eq:secondlaw} entropy production is positive
everywhere.

Let us now follow the closed circle, along which $\tau$ is constant and $F$
is periodic, such that the observer meets dust whose clocks run ahead on one
part of the circle and behind on another. As a result, the entropy the observer meets
goes up and down and returns to its starting value, as shown in
Fig.~\ref{fig:godel}. However, nowhere along the circle does the arrow
reverse; the observer is in the position of the walker by the river, except now the ``river'' brings the observer to where he started.

A closed circle returns the observer to the event of departure, however, and
we saw above that a time traveler needs an open path. Consider the helix
\begin{equation}
\phi=\lambda,\qquad t=t_0-\epsilon\lambda,
\label{eq:helix}
\end{equation}
at fixed $r$ and $z$, with
$0<\epsilon<\sinh r\,(\sqrt2\sinh r-\cosh r)$. This bound on $\epsilon$
ensures that the helix is timelike and that $e_\mu k^\mu<0$ along it (see Fig.~\ref{fig:godel}(c)), as we show in the End Matter~\footnote{Because every event of
the G{\"o}del universe can be reached from every other along a future-directed
timelike curve~\cite{Godel1949}, far more general paths are available. The
helix is merely the easiest to write down.}. Then after each turn the
traveler is
back at the same element of dust, at a proper time of that element earlier by
$4\pi a\epsilon$. In the state~\eqref{eq:solution} the dust is less relaxed
there, with $|s|$ larger by the factor $e^{8\pi\Gamma a\epsilon}$, as
Fig.~\ref{fig:godel}(b) shows. The traveler has aged during the turn, and if a record of the later,
more relaxed state survives the trip, he can wait beside the dust
element and watch it relax into the remembered state. Achieving such a trip is costly, as a CTC in this spacetime must somewhere
exceed the speed $1/\sqrt2$ relative to the
dust~\cite{Natario2012}, meaning that the traveler needs a rocket and cannot be part of the medium.

\prlsec{When the matter goes around}The G\"odel universe also furnishes an
example of the opposite kind, because translations of $T$ are isometries and
we may therefore identify $T$ with $T+P$ for some period $P$, which closes the worldlines
of the dust. The entropy carrier now travels around CTCs itself. Let $S(T)$
be the flux of $S^\mu$ through a surface of constant $T$. Then
\eqref{eq:secondlaw} gives $\dd S/\dd T\geq0$, while the identification
demands $S(T+P)=S(T)$, so entropy production must vanish everywhere (see End Matter). In
particular, the relaxing solution~\eqref{eq:solution} is excluded and only
$\mu=\text{const}$ remains. Thus, with a single arrow, the EFT on this universe admits equilibrium and nothing else, and therefore no records can be made~\footnote{Microscopically, an isolated system on a closed worldline may still fluctuate away from equilibrium and recur~\cite{Gavassino2025}. Such recurrences erase whatever they write, in line with the maximum-entropy fixed points found for quantum systems on CTCs~\cite{Deutsch1991,Ralph2010}.}. The only
alternative is to let the arrow flip at two values of $T$, which is the
two-route curve of Fig.~\ref{fig:circle}(a). In neither case does anything
travel into its own past.

\prlsec{Discussion}In this Letter we asked whether a closed timelike curve
is enough to make a time machine, and we argued that it is not. We proposed
that the arrow of time be read off from the sign of local entropy production
in the rest frame of the matter, and we sorted CTCs into two-route curves,
along which this arrow reverses, and one-way curves, along which it does not.
Only the latter satisfy our proposed necessary condition for time travel. We then showed, with diffusion in the G\"odel
universe as a toy model, that one-way curves are compatible with the second
law, provided that the entropy is carried by matter that crosses the curve
and does not circulate along it. We note that this calculation holds in the probe limit and leaves open
the lifetime of a physical memory.

Our results can be taken in two directions. On the one hand, time travel
cannot be ruled out by the entropy argument alone---a one-way CTC passes this thermodynamic test. On the other hand, we may postulate that
time travel is impossible. This postulate turns out to be weaker than
chronology protection, as it forbids one-way curves and leaves two-route
curves untouched. As faster-than-light transport of any kind allows CTCs to be assembled~\cite{Everett1996}, the usual reasoning takes the
impossibility of time travel to exclude warp drives. With the narrower criterion, however, this conclusion no longer follows automatically, and we may remain optimistic about warp drives even in a world without time machines.

This work admits generalizations and applications in many directions. First,
consider how a traveler might exchange entropy with the dust.
A battery-powered detector could record the local charge density
and release waste heat into the thermal bath comoving with successive
dust elements. Each element would carry the deposited entropy
along its own open worldline. In particular, heat released on arrival at
the earlier event could affect the very state recorded at departure.
Including this feedback would require imposing a self-consistency
condition~\cite{Friedman1990,Novikov1992} within the EFT, as was done for a billiard ball with friction in a wormhole spacetime~\cite{Mikheeva1993}. Second, the EFT
describes signals that move slowly relative to the dust, and we assumed that
the faster degrees of freedom remain in thermal equilibrium. Thermal states of this kind have been used formally~\cite{Huang1991,Radu2002}, but whether a quantum field theory in the G\"odel universe admits one is, as far as we know, an open question. Finally, wormholes and warp drives carry an
observer through regions with little or no matter, where the observer's own
arrow has to be matched onto that of the matter on arrival. Sorting the known
time-machine spacetimes into one-way and two-route cases would tell us which
of them are genuine time machines.

\begin{acknowledgments}
\textit{Acknowledgments}---M.J.L. acknowledges support from the National Science Foundation (NSF)
Convergence Accelerator Award No.~2235945. M.L. is partially supported by the
Class of 1947 Career Development Chair and support from R.~Wachnik.
\end{acknowledgments}

\textit{Data availability}---No data were created or analyzed in this study.

\nocite{Lossev1992,Schulman1999,Ralph2010}
\bibliography{letter}

\section*{End Matter}

\emapp{A}{Two charts for the G\"odel universe}The cylindrical
chart of the main text makes the CTCs easy to see, whereas the dynamics of the
dust is easiest to work out in G\"odel's original
coordinates~\cite{Godel1949}, which we denote by $(t_c,x,y,z_c)$. In these
coordinates the metric reads
\begin{equation}
\dd s^2=a^2\big[-(\dd t_c+e^{x}\dd y)^2+\dd x^2+\tfrac12e^{2x}\dd y^2+\dd z_c^2\big],
\label{eq:cartesian}
\end{equation}
and the dust has $u=a^{-1}\pd_{t_c}$. The two charts are related by
\begin{align}
e^{x}&=\cosh2r+\cos\phi\sinh2r,\qquad ye^{x}=\sqrt2\sin\phi\sinh2r,\nonumber\\
t_c&=2t+F(r,\phi),\qquad z_c=2z,\nonumber\\
F&=\sqrt2\,\big[2\arctan\!\big(e^{-2r}\tan\tfrac{\phi}{2}\big)-\phi\big],
\label{eq:F}
\end{align}
for $|\phi|<\pi$, with $F$ continued periodically. As a result, the clock
$T=at_c$ carried by each element of dust differs from its proper time
$\tau=2at$ in the cylindrical chart by the offset $aF$, which is the origin
of the second relation in~\eqref{eq:solution}.

Notice that the surfaces of constant $T$ are not orthogonal to the dust. In
fact no surfaces are, because the dust rotates. To see this, consider the
orthonormal frame
\begin{equation}
e_1=\frac1a\pd_x,\quad
e_2=\frac{\sqrt2}{a}\big(e^{-x}\pd_y-\pd_{t_c}\big),\quad
e_3=\frac1a\pd_{z_c},
\label{eq:frame}
\end{equation}
which spans the directions orthogonal to $u^\mu$, such that
$\Delta^{\mu\nu}=\sum_ie_i^\mu e_i^\nu$. These vector fields do not commute
among themselves; in particular
\begin{equation}
[e_1,e_2]=-\frac1a\,e_2-\frac{\sqrt2}{a}\,u,
\label{eq:bracket}
\end{equation}
meaning that no family of surfaces can be tangent to all three. We will make
use of this fact in Appendix D. In terms of
$\mathcal{D}_y\equiv e^{-x}\pd_y-\pd_{t_c}$, the conservation equation
$\nabla_\mu J^\mu=0$ becomes
\begin{equation}
a\chi\,\pd_{t_c}\mu=\sigma\big[\pd_x^2+\pd_x+2\mathcal{D}_y^2+\pd_{z_c}^2\big]\mu .
\label{eq:diffusion}
\end{equation}
Then inserting~\eqref{eq:solution} with $Z=az_c$ gives
$2D\Gamma^2+\Gamma-Dq^2=0$, the decaying root of which is
$\Gamma=[(1+8D^2q^2)^{1/2}-1]/(4D)$.

\emapp{B}{Effective action and the second law}Here we sketch
how the currents~\eqref{eq:currents} and the second
law~\eqref{eq:secondlaw} arise, following
Refs.~\cite{Crossley2017,Liu2018,Glorioso2016}. The fields are two phases
$\varphi_r$ and $\varphi_a$, one for each combination of the two legs of the
Schwinger-Keldysh contour, which enter the action through
$B_{r\mu}=\pd_\mu\varphi_r$ and $B_{a\mu}=\pd_\mu\varphi_a$. How should the
flat-space construction be adapted to a curved background? In flat space the
theory tells time from space by means of the rest frame of the medium. On a
background with a flow, we therefore let the component of $B_r$ along $u^\mu$
play the role of the time component, and the Lie derivative $\Lie_u$ play the
role of the time derivative. In particular, the chemical potential is
$\mu=u^\mu B_{r\mu}$, and we require the action to be invariant under shifts
of $\varphi_r$ by any function that is constant along the dust worldlines,
which expresses the fact that each element of dust may be rephased
independently~\cite{Liu2018}. To leading order in derivatives and to second
order in $B_a$, the most general Lagrangian is then
\begin{equation}
\mathcal{L}=\chi\mu\,u^\mu B_{a\mu}
-\sigma\Delta^{\mu\nu}B_{a\mu}(\Lie_uB_r)_\nu
+\frac{i\sigma}{\beta}\Delta^{\mu\nu}B_{a\mu}B_{a\nu},
\label{eq:action}
\end{equation}
where $(\Lie_uB_r)_\nu=\pd_\nu\mu$ in the absence of external fields. Varying
with respect to $\varphi_a$ yields $\nabla_\mu J^\mu=0$ with the current
of~\eqref{eq:currents}.

Further, the fact that the medium is thermal is encoded in the dynamical
Kubo-Martin-Schwinger (KMS) symmetry, which acts as
\begin{equation}
B_r\to-\Theta^*B_r,\qquad
B_a\to-\Theta^*\big(B_a+i\beta\Lie_uB_r\big),
\label{eq:dkms}
\end{equation}
where $\Theta$ is an isometry that reverses $u^\mu$ and $\Theta^*$ is the
pullback by it. In flat space $\Theta$ would be time reversal. Here time
reversal alone is not an isometry, because it reverses the sense in which the
dust rotates, and we take instead
\begin{equation}
\Theta:(t,r,\phi,z)\to(-t,r,-\phi,z),
\label{eq:theta}
\end{equation}
which reverses time and reflects space such that the rotation is preserved.
One can check that under~\eqref{eq:dkms} the Lagrangian~\eqref{eq:action}
returns to itself, evaluated at the reflected point, up to the total
derivative $i\nabla_\mu V_0^\mu$ with $V_0^\mu=\tfrac12\beta\chi\mu^2u^\mu$,
where we have used the fact that $u^\mu$ is Killing. This check fixes the
coefficient of the last term of~\eqref{eq:action} in terms of $\sigma$ and
$\beta$, which is the Einstein relation between noise and dissipation. The
procedure of Ref.~\cite{Glorioso2016} then furnishes the entropy current
$S^\mu=V_0^\mu-\beta\mu J^\mu$, which is the expression
in~\eqref{eq:currents}, and its divergence obeys the off-shell identity
\begin{equation}
\nabla_\mu S^\mu=\beta\sigma\Delta^{\mu\nu}\pd_\mu\mu\,\pd_\nu\mu
-\beta\mu\nabla_\mu J^\mu .
\end{equation}
Finally, the sign of the first term is fixed by the requirement that the
imaginary part of the action be non-negative, i.e.~that $\sigma\geq0$.

\emapp{C}{The helix}For the curve~\eqref{eq:helix} the tangent
is $k=\pd_\phi-\epsilon\,\pd_t$, and from~\eqref{eq:metric} we find
\begin{align}
k_\mu k^\mu&=4a^2\big[\sinh^2\!r\cosh^2\!r-(\sqrt2\sinh^2\!r-\epsilon)^2\big],\nonumber\\
u_\mu k^\mu&=-2a\,(\sqrt2\sinh^2\!r-\epsilon).
\label{eq:helixnorm}
\end{align}
Thus the helix is timelike with $e_\mu k^\mu<0$ when
$\epsilon<\sinh r\,(\sqrt2\sinh r-\cosh r)$, and this bound is positive only
for $\sinh r>1$. Each turn costs the traveler the proper time
$2\pi(-k_\mu k^\mu)^{1/2}$ and lowers $t$ by $2\pi\epsilon$, meaning that the
dust it meets is younger by $4\pi a\epsilon$. Since $F$ is periodic, the
clock reading $T$ drops by the same amount, which leads to the factor
$e^{8\pi\Gamma a\epsilon}$ quoted in the main text. In the language
of~\eqref{eq:decomp}, the first term is positive all along the helix, because
every element of dust is relaxing, and the second term is negative on
average, because the traveler keeps moving toward dust whose clocks read
less.

\emapp{D}{Closing the dust worldlines}Let us spell out the
argument of the main text. For disturbances that decay away from the region
of interest, Gauss's theorem, which is unaffected by the presence of
CTCs~\cite{Friedman1990}, gives
\begin{equation}
\frac{\dd S}{\dd T}=\int\!\dd^3x\,\sqrt{-g}\;\nabla_\mu S^\mu\geq0,
\end{equation}
where $S(T)$ is the flux of $S^\mu$ through the surface of constant $T$ and
the integral runs over that surface. If we identify $T$ with $T+P$, then
$S(T)$ is periodic, and the integrand must therefore vanish. By
\eqref{eq:secondlaw} this requires $e_i^\mu\pd_\mu\mu=0$ for $i=1,2,3$, and
\eqref{eq:bracket} then gives $u^\mu\pd_\mu\mu=0$ as well, such that $\mu$
is constant. We stress that this conclusion holds within the EFT. An isolated
microscopic system on a closed worldline may still fluctuate and
recur~\cite{Gavassino2025}, but a recurrence erases whatever it writes.

\emapp{E}{Slow signals and the regime of validity}The
first-order equation~\eqref{eq:diffusion} contains two time derivatives, with
the sign that makes evolution in $t_c$ ill-posed at microscopic scales. This
is the familiar difficulty of first-order dissipative theories in frames
other than the rest frame of the medium~\cite{Hiscock1985,Kostadt2000}, and a
rotating medium has no global rest frame. Notice that it is harmless within
the derivative expansion, where the offending term is of higher order, which
is why $\Gamma$ differs from $Dq^2$ only at relative order $D^2q^2$.

A related point concerns causality. Consider the metric
$g_v=g+(1-v^2)\,u\otimes u$, whose cones contain the directions that are
slower than $v$ relative to the dust. Its inverse has
\begin{equation}
g_v^{t_ct_c}=-\frac{1-2v^2}{a^2v^2},
\end{equation}
so for $v<1/\sqrt2$ the coordinate $t_c$ increases along every such path and
none can close. Metrics of this family have appeared before; their causal
members were classified in Ref.~\cite{Reboucas1983}, and a global time
function for them was exhibited in Ref.~\cite{Bengtsson2006}. What we add is
their reading as the cones of slow excitations of the dust, which sharpens
the bound of Ref.~\cite{Natario2012} from closed curves to all paths. As a
result, the diffusing charge does not notice the CTCs to any order in the
derivative expansion. Carriers that outrun this bound can reach their own
past~\cite{Franchi2009}. We expect their contribution to be exponentially
small in $a/D$, and we have not attempted to compute it.

\end{document}